\documentclass[pdflatex,sn-mathphys-num]{sn-jnl}
\usepackage[T1]{fontenc}
\usepackage{lmodern}
\usepackage{graphicx}
\usepackage{amsmath,amssymb,amsfonts,amsthm,mathtools}
\usepackage[title]{appendix}
\usepackage{xcolor,microtype}
\usepackage{xurl}
\hypersetup{pdftitle={The 8/7 ground-state energy law for weakly coupled critical Ising chains},
 pdfauthor={Zhongpu Qiu, Yuqi Qing, Yuan Jiang, Jiazhen Liu},
 pdfsubject={Weakly coupled critical Ising chains; preprint},
 pdfkeywords={quantum Ising model, coupled chains, criticality, dimensional crossover},
 bookmarksnumbered=true,bookmarksdepth=2,pdfdisplaydoctitle=true}
\allowdisplaybreaks[1]
\theoremstyle{plain}
\newtheorem{theorem}{Theorem}
\newtheorem{proposition}[theorem]{Proposition}
\newtheorem{lemma}[theorem]{Lemma}

\newcommand{\E}{\mathbb E}
\newcommand{\Tr}{\operatorname{Tr}}
\newcommand{\ad}{\operatorname{ad}}
\newcommand{\arsinh}{\operatorname{arsinh}}
\newcommand{\artanh}{\operatorname{artanh}}

\newcommand{\norm}[1]{\lVert #1\rVert}
\newcommand{\av}[1]{\langle #1\rangle}
\newcommand{\HH}{\mathcal H}

\newcommand{\Id}{\mathbf 1}

\begin{document}
\title[Weakly coupled critical Ising chains]{The $8/7$ ground-state energy law for\\weakly coupled critical Ising chains}

\author*[1,2]{\fnm{Zhongpu} \sur{Qiu}}\email{\href{mailto:slszqzp@outlook.com}{slszqzp@outlook.com}}
\author[3]{\fnm{Yuqi} \sur{Qing}}
\author[1]{\fnm{Yuan} \sur{Jiang}}
\author*[4]{\fnm{Jiazhen} \sur{Liu}}\email{\href{mailto:liujiazhen@fudan.edu.cn}{liujiazhen@fudan.edu.cn}}

\affil[1]{\orgdiv{School of Systems Science}, \orgname{Beijing Normal University},\\\orgaddress{\city{Beijing}~\postcode{100875}, \country{China}}}
\affil[2]{\orgname{Shanghai Artificial Intelligence Laboratory}, \orgaddress{\city{Shanghai} \postcode{200232}, \country{China}}}
\affil[3]{\orgdiv{Tsung-Dao Lee Institute}, \orgname{Shanghai Jiao Tong University},\\\orgaddress{\city{Shanghai}~\postcode{201210}, \country{China}}}
\affil[4]{\orgdiv{Research Institute of Intelligent Complex Systems}, \orgname{Fudan University}, \orgaddress{\city{Shanghai} \postcode{200433}, \country{China}}}

\abstract{How much does a quantum magnet lower its energy when its chains, each at criticality, begin to interact? For transverse-field Ising chains we prove that the ground-state energy gain per spin is asymptotic to a positive constant times $|g|^{8/7}$, where $g$ is the interchain exchange. With Pauli spins and unit intrachain exchange, the constant is $4^{-1/7}$ times the pressure amplitude of a stack of classical square-lattice Ising planes of the same width. The asymptotic holds uniformly from the two-leg ladder to the infinite array. The key is to control the time-discretization error in the small energy difference itself, so that the time step and the coupling may vanish at unrelated rates. The mean interchain correlation follows a $1/7$ power law, and the minimum energy cost of prescribing it follows an eighth-power law. In the weak-coupling limit, one eighth of the exchange gain pays for the increase in the total intrachain energy.}

\maketitle
\makeatletter
\let\@oddhead\@empty\let\@evenhead\@empty
\makeatother

\section{From planes to chains}\label{sec:intro}
Place two critical quantum Ising chains side by side. Switch on a weak ferromagnetic exchange between them, but leave the chains in the product of their symmetric ground states. The energy does not change: the mean interchain spin product is zero. The coupled ground state can do better by aligning neighboring spins. How much energy does it gain, and how much of the exchange gain is spent changing the chains themselves?

We use Pauli matrices $X,Z$ with eigenvalues $\pm1$. The Hamiltonian is
\begin{equation}\label{eq:H}
 H=-J\sum_{x,j}Z_{x,j}Z_{x+1,j}-\Gamma\sum_{x,j}X_{x,j}
       -g\sum_{x,j} Z_{x,j}Z_{x,j+1},\qquad J>0,\quad \Gamma\ge0.
\end{equation}
Each bond is counted once. The chain coordinate $x$ ranges over $\mathbb Z$. The row coordinate $j$ ranges over $\{1,\ldots,h\}$ with open ends or over $\mathbb Z$ for $h=\infty$. We write $e_{J,\Gamma,h}(g)$ for the thermodynamic ground-state energy per spin. Our main result for the infinite array is
\begin{equation}\label{eq:front}
 \boxed{\displaystyle e_{J,J,\infty}(0)-e_{J,J,\infty}(g)
     =\frac{A_{\infty,\square}}{(4J)^{1/7}}\,|g|^{8/7}+o_J(|g|^{8/7}).}
\end{equation}
Here $A_{\infty,\square}$ is the pressure amplitude of a stack of classical square-lattice Ising planes, defined in \eqref{eq:A}. We keep $\Gamma=J$ as $g$ varies. It is the \emph{isolated chains} that are critical; we do not tune the coupled magnet along its critical curve. The same amplitude conversion holds for every open ladder, with the corresponding finite stack on the classical side.

\begin{figure}[t]
\centering\includegraphics[width=.985\linewidth]{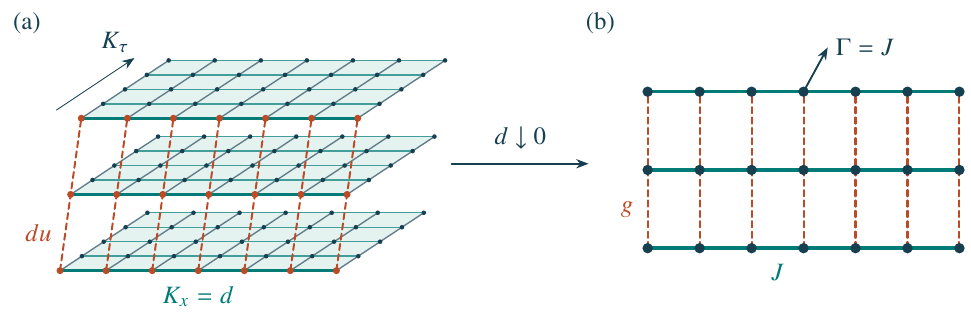}
\caption{Three planes become three chains. (a) In each classical plane the slanting bonds $K_\tau$ run in imaginary time. The dashed bonds join planes at a common time, with $u=g/J$ and dimensionless time step $d$. (b) The dashed bonds survive as the exchange $g$ between quantum chains. The time bonds generate the transverse field.}\label{fig:planes}
\end{figure}

\paragraph{Why \texorpdfstring{$8/7$}{8/7}?}
The order field of a critical chain has scaling dimension $1/8$ \cite{Pfeuty}. At decoupling the product of two such fields has dimension $1/4$ in the two space--time coordinates of a chain. The coupling thus has scaling dimension $2-1/4=7/4$. This suggests a length scale $|g/J|^{-4/7}$ and an energy density of order $J|g/J|^{8/7}$. The question is whether the rescaled lattice energy has a limit and, if so, what fixes its coefficient.

\paragraph{Which direction becomes time?}
Choosing imaginary time \emph{within} each classical plane leaves the weak coupling as a spatial bond (Figure~\ref{fig:planes}). The transfer matrix then describes the quantum magnet as the time step $d$ vanishes \cite{Suzuki}. At $\Gamma=J$ the isolated classical planes stay critical even as one planar interaction tends to zero and the other to infinity.

\paragraph{Why compare differences?}
The classical pressure law takes $g\to0$ at fixed $d$; the quantum correspondence takes $d\to0$ at fixed $g$. The classical remainder can depend on $d$. Approximating the two ground-state energies separately can leave an error larger than their difference. Even multiplicative bounds on individual partition functions, as in \cite{Childs}, give only additive errors after taking logarithms.

We vary the \emph{coupling} instead. For small $d$ and small positive $g$, the discrete-time gain lies between the quantum gains at $(1-Cd^2)g$ and $(1+Cd^2)g$. A single $C$ works for all widths. Thus fixed classical geometries suffice to determine the quantum amplitude.

\paragraph{Earlier work.}
For two chains LeClair, Ludwig and Mussardo studied the integrable continuum perturbation by the spin product \cite{LLM98}. Baseilhac \cite[Example~1]{Baseilhac} gives the continuum vacuum energy and a $1/7$ law for the coincident spin product, with a different coefficient at infinite separation. See also \cite{JSW20} for the product field in bounded domains and \cite{FPV} for finite-size scaling of two coupled quantum Ising models.

For arrays, Carr and Tsvelik \cite{CT} study the spectrum and response using chain mean field and the random phase approximation. Konik and Adamov \cite{KA} compare ground energies for arrays of massive chains by a numerical renormalization group. Wu and Kaul \cite{WK} study excitation masses of weakly coupled critical chains.

The crossover argument of Liu and Stanley \cite{LS72} and the homogeneity weights of Harbus, Hankey, Stanley and Chang \cite{HHSC73} predict the classical exponent. Shmalo treats the infinite square stack and its one-sided derivatives at positive coupling tending to zero \cite[Theorem~2 and Corollary~5]{ShmaloPressure}, and subsequently the bilayer and infinite-stack response \cite[Theorem~12]{ShmaloLayers}. The rectangular amplitudes, width bounds and bulk decoupling slopes in \cite{QiuPressure} are our starting point. For related field and threshold problems see \cite{QiuResponse,XuPlanes}.

\paragraph{The lattice result.}
We identify the energy amplitude for \eqref{eq:H} even as the width grows and $g$ vanishes. This also answers the opening question. Turn off the exchange without changing a translation-invariant coupled ground state: the energy left above the decoupled minimum is asymptotically one eighth of the exchange gain (Section~\ref{sec:observable}).

\section{Main results}\label{sec:results}
\subsection{The energy gained by coupling the chains}
Write $a=\Gamma/J$, $u=g/J$ and
\begin{equation}\label{eq:gain}
 P_{a,h}(u)=\frac{e_{J,\Gamma,h}(0)-e_{J,\Gamma,h}(g)}{J},\qquad
 P_h=P_{1,h},\quad \rho_h=1-1/h,\quad \kappa_h=\rho_h^{-1},
\end{equation}
where $1/\infty=0$ and $h\in\HH:=\{2,3,\ldots\}\cup\{\infty\}$. There are $h-1$ interfaces in an open stack of $h$ chains, so $\rho_h$ is the number of transverse bonds per spin. Flipping alternate rows about the $X$ axis makes the gain even, and the variational principle makes it convex.

Limits along rectangular boxes exist by tiling: deleting an interaction changes the lowest eigenvalue by at most its norm. Thus periodizing the long directions costs a vanishing energy per spin. This also permits the use of even transverse periods in the bulk.

Consider a stack of rectangular nearest-neighbor Ising planes, with transverse bonds joining matching sites of adjacent planes. For intraplane couplings $K=(K_x,K_\tau)$, write $F_{h,K}(s)$ for the increment of the zero-field pressure $|\Lambda|^{-1}\log Z_\Lambda$ between interplane couplings $0$ and $s$, in the thermodynamic limit. The logarithm is natural and the exponent contains $+s\sigma\sigma'$ once per interplane bond. With $K_\square=\tfrac12\log(1+\sqrt2)$ in both directions, put
\begin{equation}\label{eq:A}
 A_{h,\square}=\lim_{s\downarrow0}\frac{F_{h,\square}(s)}{s^{8/7}},\qquad
 B_h=4^{-1/7}A_{h,\square},\qquad p=8/7.
\end{equation}

\begin{theorem}[Quantum energy and alignment]\label{thm:main}
The constants $B_h$ are finite and bounded away from zero and infinity uniformly in $h\in\HH$. As $u\downarrow0$,
\begin{equation}\label{eq:asymp}
 P_h(u)=B_h u^{8/7}(1+o(1)),\qquad
 P'_{h,\pm}(u)=\tfrac87 B_h u^{1/7}(1+o(1)),
\end{equation}
with both errors uniform in $h$. Moreover
\begin{equation}\label{eq:height}
 \kappa_h B_h\le B_\infty\le\kappa_h^{8/7}B_h \qquad(2\le h<\infty).
\end{equation}
Thus $P_{h(u)}(u)/u^{8/7}\to B_\infty$ whenever $h(u)\to\infty$. For arbitrary transverse field the exact slopes at decoupling are
\begin{equation}\label{eq:slopes}
 P'_{a,h,+}(0)=-P'_{a,h,-}(0)=\rho_h(1-a^2)_+^{1/4}.
\end{equation}
\end{theorem}

\noindent The signs $-$ and $+$ on a derivative mean left and right, respectively. These are derivatives of the \emph{gain}; for the energy itself the signs reverse. In particular the cusp at zero interchain exchange for $0\le\Gamma<J$ is proportional to the square of the spontaneous chain magnetization \cite{Pfeuty}. If one uses the numerical enclosure in \cite[Theorem 1]{QiuPressure}, then
\begin{equation}\label{eq:band}
 0.747017\times 4^{-1/7}<B_\infty<2.580\times 4^{-1/7}.
\end{equation}
Only this enclosure uses the separate numerical estimates in \cite{QiuPressure}.

\subsection{The cost of interchain alignment}
Consider states invariant under translations along the chains and, in the bulk, across them. Let $c$ be the interchain $ZZ$ sum per spin and $D$ the excess energy per spin of the uncoupled Hamiltonian in units of $J$. For an open ladder,
\begin{align*}
 c &= \frac1h\sum_{j=1}^{h-1}\av{Z_{0,j}Z_{0,j+1}},\\
 D &= \frac1h\sum_{j=1}^h\av{-Z_{0,j}Z_{1,j}-aX_{0,j}}-\frac{e_{J,\Gamma,h}(0)}{J}.
\end{align*}
In the bulk $c=\av{Z_{0,0}Z_{0,1}}$ and the row average in $D$ is replaced by its $j=0$ term. The average per \emph{existing bond} is $c/\rho_h$; in particular it is $2c$ for a two-leg ladder.

In these units a state earns $uc$ from exchange and pays $D$ in chain energy. Its net gain is $uc-D$. What is the least it can pay at a prescribed mean $c$? Write $I_{a,h}(c)$ for the minimum of $D$ under this constraint, allowing mixed states. The constraint fixes an expectation, not the outcome of a measurement.

Both \eqref{eq:cost} and \eqref{eq:split} below concern $a=1$. If the width varies, the energy tolerance in \eqref{eq:split} is understood along the chosen family $h=h(u)$. The final assertion about the zero set holds for all $a\ge0$.

\begin{theorem}[Energy cost of interchain alignment]\label{thm:cost}
At $a=1$, uniformly in $h\in\HH$,
\begin{equation}\label{eq:cost}
 I_{1,h}(c)=\frac{7^7}{8^8 B_h^7}|c|^8(1+o(1))\qquad(c\to0).
\end{equation}
As $u\downarrow0$, every family of translation-invariant states as specified above with energy density within $o(Ju^{8/7})$ of the coupled minimum, including exact minimizers, satisfies
\begin{equation}\label{eq:split}
 c\sim\tfrac87 B_h u^{1/7},\qquad
 \frac{uc}{P_h(u)}\longrightarrow\frac87,\qquad
 \frac{D}{P_h(u)}\longrightarrow\frac17,\qquad \frac{D}{uc}\longrightarrow\frac18 .
\end{equation}
The width may depend on $u$. For any $a\ge0$, the zero set of $I_{a,h}$ is precisely $|c|\le\rho_h(1-a^2)_+^{1/4}$.
\end{theorem}

\subsection{Controlling the error in the gain}
For $a>0$ take $d>0$ small enough that $a\tanh d<1$, and set
\begin{equation}\label{eq:K}
 \begin{gathered}
 t=\tanh d,\qquad \gamma=\artanh(a t),\\
 K(d,a)=\left(d,-\tfrac12\log(a t)\right),\qquad
 P^{[d]}_{a,h}(u)=\frac{F_{h,K(d,a)}(du)}{d}.
 \end{gathered}
\end{equation}
At $a=1$ this is the usual symmetric step with $\gamma=d$. Away from criticality it is the exact identity $\tanh\gamma=a\tanh d$, not just the expansion $\gamma=ad+O_a(d^3)$, that preserves the factor $a-z$ in the single-chain symbol. We use this adjusted step only as a comparison family.

\begin{theorem}[Relative comparison]\label{thm:comparison}
For each $1\le M<\infty$ there are $C,d_0>0$, independent of $h$, with $M\tanh d_0<1$ and $Cd_0^2<1$, such that for $0<a\le M$, $0<d<d_0$, $0\le u\le1$ and $h\in\HH$,
\begin{equation}\label{eq:comparison}
 \boxed{\quad P_{a,h}((1-Cd^2)u)\le P^{[d]}_{a,h}(u)
                 \le P_{a,h}((1+Cd^2)u).\quad}
\end{equation}
At criticality the coupling comparison also holds on finite rings as specified in Section~\ref{sec:ring}. For the thermodynamic critical gains there are $C',u_0>0$ such that, for $0<d<d_0$,
\begin{equation}\label{eq:relative}
 \sup_{h\in\HH,\ 0<u\le u_0}
 \left|\frac{P^{[d]}_{1,h}(u)}{P_h(u)}-1\right|\le C' d^2,
 \qquad
 \lim_{d,u\downarrow0}\sup_{h\in\HH}
 \left|\frac{P^{[d]}_{1,h}(u)}{B_h u^{8/7}}-1\right|=0 .
\end{equation}
\end{theorem}

\paragraph{Order of the proof.}
The two parts of Theorem~\ref{thm:comparison} play different roles. The coupling bounds \eqref{eq:comparison} require no power law. Section~\ref{sec:limits} uses them and the fixed-plane result of Appendix~\ref{sec:classical} to deduce the energy law, and only then the relative estimate \eqref{eq:relative}. Section~\ref{sec:limits} also proves the decoupling slopes \eqref{eq:slopes}. Section~\ref{sec:observable} proves the derivative asymptotic in \eqref{eq:asymp} and Theorem~\ref{thm:cost} by convexity. Section~\ref{sec:proof} supplies the independent proof of \eqref{eq:comparison}. On finite rings we claim only the coupling bounds, not the thermodynamic power law.

\section{From classical pressure to quantum energy}\label{sec:limits}
The factor $4^{-1/7}$ comes from the two bond strengths \emph{within} a classical plane and the conversion of one time slice to an energy. We compute it at fixed width before addressing uniformity. In this section we use the coupling bounds \eqref{eq:comparison}, proved in Section~\ref{sec:proof}, but not the relative estimate \eqref{eq:relative}.

\subsection{The factor of four}
At $a=1$ the identity $\sinh(2K_\tau)=1/\sinh(2d)$ puts $K(d,1)$ on the classical critical curve for \emph{every} $d$. For each fixed $d>0$, Proposition~\ref{prop:planes} gives
\begin{equation}\label{eq:fixedd}
 b_h(d):=\lim_{u\downarrow0}\frac{P^{[d]}_{1,h}(u)}{u^p}
 = A_{h,\square}\left[\frac d2\left(\sinh(2d)+\frac{1}{\sinh(2d)}\right)\right]^{1/7}.
\end{equation}
Here the power of $d$ comes from $(du)^p/d=d^{1/7}u^p$, and the hyperbolic functions come from the rectangular amplitude ratio \eqref{eq:class}. Only the reciprocal hyperbolic sine survives multiplication by $d$ in the limit. Thus the bracket tends to $1/4$.

To determine the quantum coefficient we run the comparison in reverse. Put $c_\pm=1\pm Cd^2$ in \eqref{eq:comparison}. At fixed small $d$, substitute $u/c_+$ and $u/c_-$, respectively, to obtain
\[
 \frac{b_h(d)}{c_+^p}\le\liminf_{u\downarrow0}\frac{P_h(u)}{u^p}
 \le\limsup_{u\downarrow0}\frac{P_h(u)}{u^p}\le\frac{b_h(d)}{c_-^p} .
\]
Now let $d\downarrow0$. This proves the first limit in \eqref{eq:asymp} for fixed $h$, including $h=\infty$. In particular the normalization in \eqref{eq:front} follows from $J B_\infty |g/J|^p$. Equivalently, to leading order in dimensionless variables,
\begin{equation}\label{eq:dictionary}
 P_h(u)=4F_{h,\square}(u/4)+o(|u|^{8/7}).
\end{equation}
This is an asymptotic identity, not a finite-coupling duality. In particular the square lattice enters through its amplitude; it is not the geometry of a small time step.

\begin{figure}[!hbtp]
\centering\includegraphics[width=.985\linewidth]{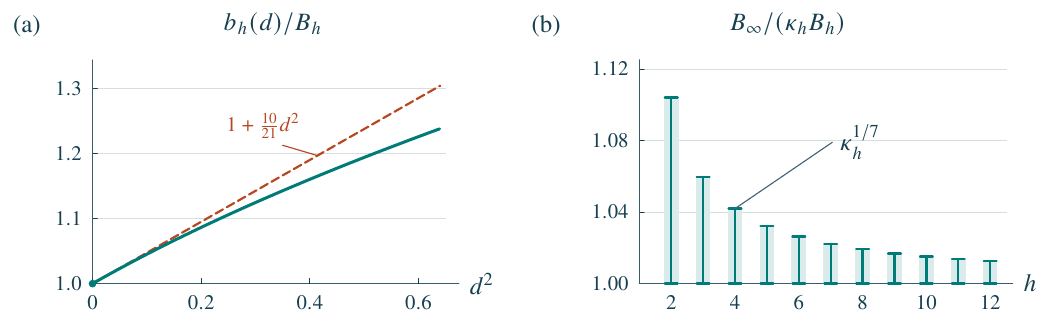}
\caption{Two controls on the amplitude. (a) The solid curve is the fixed-step amplitude ratio in \eqref{eq:sharp}, after taking $u\downarrow0$. The dashed line is its tangent at $d^2=0$. (b) Each vertical segment is the \emph{allowed interval} $[1,\kappa_h^{1/7}]$ from \eqref{eq:height} for the indicated ratio, not a measurement of $B_h$. Both panels show analytic expressions.}\label{fig:limits}
\end{figure}

\subsection{Uniformity in the number of chains}
An open ladder is missing one interface per block of $h$ rows. Correcting this count by $\kappa_h$ leaves a possible amplitude ratio of at most $\kappa_h^{1/7}$ (Figure~\ref{fig:limits}b). To control the remainders as well, we compare the gains before taking their small-coupling limits.

Fix $a>0$ and $0\le u\le1$. Apply \eqref{eq:stack} at $s=du$ and $s=du/\kappa_h$, using respectively the lower and upper bounds. Divide by $d$ and let $d\downarrow0$ in \eqref{eq:comparison}, using continuity. The case $a=0$ follows directly from the commuting Hamiltonian. In particular,
\begin{equation}\label{eq:qheight}
 P_\infty(u/\kappa_h)\le P_h(u)\le P_\infty(u)/\kappa_h.
\end{equation}
Taking $u\downarrow0$ proves \eqref{eq:height}. For all $h\ge H$ the two bounds divided by $u^p$ differ from $B_\infty$ by at most $O(1/H)+o(1)$, where the latter error is that of the bulk law on $(0,u]$. The same $O(1/H)$ controls $B_h-B_\infty$. For the finitely many smaller heights use their individual limits. This proves uniformity and the positive uniform bounds for $B_h$. Applying the same reasoning directly to the square stack makes the remainder in \eqref{eq:dictionary} uniform as well.

\subsection{Relative error and its sharp order}
For any convex $P$ with $P(0)=0$, increasing on the positive half-line, the differences $|P((1\pm\epsilon)u)-P(u)|$ are at most $\epsilon(P(2u)-P(u))$ for $0<\epsilon<1$. The uniform law just proved bounds $P_h(2u)/P_h(u)$ for all sufficiently small $u$. Hence \eqref{eq:comparison} implies both assertions of \eqref{eq:relative}, with no comparison between the sizes of $d$ and $u$.

The order in $d$ is sharp for a uniform relative bound. Already at fixed $h$, \eqref{eq:fixedd} and the energy law imply
\begin{equation}\label{eq:sharp}
 \lim_{u\downarrow0}\frac{P^{[d]}_{1,h}(u)}{P_h(u)}
 =\big[2d\big(\sinh(2d)+1/\sinh(2d)\big)\big]^{1/7}
 =1+\frac{10}{21}d^2+O(d^4).
\end{equation}
Figure~\ref{fig:limits}a shows why the uniform $O(d^2)$ cannot be replaced by $o(d^2)$. The coefficient $10/21$ is for this order of limits, not an expansion uniform in $u$.

\subsection{One-sided slopes at decoupling}
For arbitrary fixed $a>0$, the classical plane in \eqref{eq:K} has
\[
 \eta_d=\sinh(2d)\sinh(2K_\tau)=\frac{1-a^2t^2}{a(1-t^2)}\longrightarrow 1/a.
\]
At fixed $d$, the classical right slope of $P^{[d]}_{a,h}$ at zero is $\rho_h(1-\eta_d^{-2})_+^{1/4}$ by Proposition~\ref{prop:planes}. The factor $d$ in the interplane bond cancels the denominator $d$. Divide \eqref{eq:comparison} by $u$, take $u\downarrow0$, and then $d\downarrow0$. Convexity ensures that the right slope exists. This proves \eqref{eq:slopes} by evenness. If $a=0$, all terms commute and $P_{0,h}(u)=\rho_h|u|$ directly.

\section{What the energy law says about the ground state}\label{sec:observable}
\paragraph{Two ways to pose the same problem.}
Fixing the exchange $u$ lets the state choose its alignment $c$. Fixing $c$ instead asks for the smallest chain cost $D$. Because both quantities are local expectations, we can pass between the two problems by convex duality. The set of attainable pairs is compact and convex: the invariant state space is weak-star compact and convex, and for a fixed ladder the row average contains only finitely many terms. The possible values of $c$ fill $[-\rho_h,\rho_h]$, using the aligned and row-alternating $Z$ product states and their mixtures. Average over the two transverse translates when necessary. The lower boundary $I_{a,h}$ is closed and convex, with value $+\infty$ off that interval. Alternating row flips, again followed by a translate average if needed, give evenness.

Restriction to large boxes gives one variational bound; tiling with independent copies of a finite-box minimizing state and averaging the origin gives the other, since the omitted bonds have vanishing density. Consequently the two closed convex functions satisfy
\begin{equation}\label{eq:duality}
 P_{a,h}(u)=\max_c\{uc-I_{a,h}(c)\},\qquad
 I_{a,h}(c)=\sup_{u\in\mathbb R}\{uc-P_{a,h}(u)\}.
\end{equation}
The second equality is convex biconjugacy. The distinction between an expectation and an eigenvalue matters here: the bond sum need not commute with the uncoupled Hamiltonian. The eighth power here is the convex dual of the energy exponent. The same dual power occurs for a different observable, the tail of a classical overlap field in \cite[Theorem~17]{ShmaloLayers}. The zero set is the subgradient interval of $P_{a,h}$ at zero, giving the last assertion of Theorem~\ref{thm:cost} by \eqref{eq:slopes}.

\begin{figure}[t]
\centering\includegraphics[width=.96\linewidth]{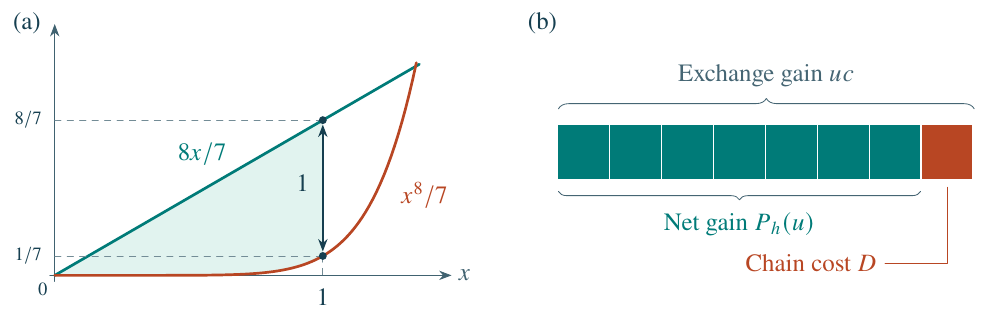}
\caption{Energy accounting at criticality. (a) At $x=c/c_*$, normalize by the net gain $P_h(u)$ and take $c_*=(8/7)B_h u^{1/7}$. For fixed $x$ as $u\downarrow0$, the minimum cost $I_{1,h}(c)/P_h(u)$ tends to $x^8/7$ and the exchange gain in the same units tends to $8x/7$. The exchange gain minus the cost has maximum one at $x=1$. (b) Of eight units gained from exchange, one pays for the extra energy of the chains. The curves show asymptotic functions, not fitted data.}\label{fig:energy}
\end{figure}

\paragraph{Why the fraction is one eighth.}
If $P_h$ were exactly proportional to $u^p$, the ratio $u P'_h(u)/P_h(u)$ would equal $p$. A secant argument gives the same limit for our asymptotic law and even for states that are only approximately optimal.

For $0<\epsilon<1$, the left and right slopes at $u>0$ lie between the backward and forward secants with increments $\epsilon u$. A state at energy density within $J r$ of the minimum has $0\le P_h(u)-(uc-D)\le r$. Using this same state at both comparison couplings gives
\begin{equation}\label{eq:secants}
 \frac{P_h(u)-P_h((1-\epsilon)u)-r}{\epsilon u}
 \le c\le
 \frac{P_h((1+\epsilon)u)-P_h(u)+r}{\epsilon u}.
\end{equation}
Divide by $B_hu^{p-1}$, use the uniform energy law at fixed $\epsilon$ with $r=o(u^p)$, then let $\epsilon\downarrow0$. Both secant constants tend to $p$. This proves the derivative statement of Theorem~\ref{thm:main} and $uc/P_h(u)\to8/7$. The identity $D=uc-P_h(u)+O(r)$ gives the remaining ratios in \eqref{eq:split}. Thus the cost as a fraction of the \emph{net} gain tends to $1/7$; as a fraction of the \emph{exchange} gain it tends to $1/8$.

\paragraph{Prescribing the alignment.}
For any fixed $0<\epsilon<1$ choose $u_0$ so that $(1-\epsilon) B_h u^p\le P_h(u)\le(1+\epsilon)B_h u^p$ for $0\le u\le u_0$ and all $h$. Since $P_h(u)/u$ is nondecreasing and $\inf_h P_h(u_0)/u_0>0$, sufficiently small $|c|$ restricts the supremum in \eqref{eq:duality} to this interval after replacing $c$ by $|c|$. Both comparison maxima lie there uniformly, since the optimizer for $|c|u-bu^p$ is $(|c|/(p b))^7$. Its value is $7^7|c|^8/(8^8 b^7)$. Letting $\epsilon\downarrow0$ proves \eqref{eq:cost}, and completes Theorem~\ref{thm:cost}. Figure~\ref{fig:energy} displays the resulting balance.

\paragraph{Reading the result on a ladder.}
The one-eighth fraction can be compared across widths without knowing the classical amplitude. For a two-leg ladder the correlation on a rung is $2c$: each rung serves two spins. The exchange gain per spin is therefore $Juc$, not twice that amount. Compare it with the excess energy $JD$ in the \emph{same state} after deleting the rungs. Minimizing the energy again after deletion would return the decoupled minimum and erase the cost we are measuring. The weak-coupling limit here is taken after the infinite-length limit.

\section{Comparing the two energy gains}\label{sec:proof}
We now prove \eqref{eq:comparison} without using the energy asymptotic or the classical scaling limit. Fix $1\le M<\infty$. Throughout this section $0<a\le M$ and the time step is sufficiently small depending only on $M$.

\paragraph{The difficulty with a small source.}
The transfer matrix and the quantum Hamiltonian are both exactly solvable when the chains are independent. Once we turn on the exchange, even a small operator error proportional to $d^2u$ per spin would be too large: at fixed $d$ it can dominate $u^{8/7}$ as $u\downarrow0$. We need the error to become smaller along with the response of the system.

We proceed in three steps. First we center both uncoupled generators and rotate the modes of each row so their excitation costs can be compared in a common basis (Lemma~\ref{lem:rotate}). This changes the interchain bond. Second we show that in each of the two states used in the variational comparison, the change in its expectation is small \emph{relative to that expectation} (Lemma~\ref{lem:endpoints}). Third we combine the exponentials so that the remaining error per spin is of order $d^2u^2$. A lower bound from an isolated pair of spins then suffices. Only the first step uses free fermions.

\subsection{Finite volume and centering}
Take $n$ rings of length $L\ge3$, with $N=nL$ spins. Use open transverse ends for a ladder with $n=h\ge2$ and even transverse periods $n\ge4$ when taking the bulk limit. Set
\[
\begin{gathered}
 X_0=\sum_i X_i,\qquad B=\sum_{\parallel} Z_i Z_j,\qquad W=\sum_{\perp}Z_iZ_j,\\
 K_0=B+aX_0,\qquad K_d=\frac1d\log\big(e^{dB/2} e^{\gamma X_0} e^{dB/2}\big).
\end{gathered}
\]
Here $K_d$ is an operator, whereas $K(d,a)$ in \eqref{eq:K} is a pair of classical couplings. Subtract the \emph{respective} decoupled maxima:
\[
 H_b=K_b-\lambda_{\max}(K_b)\Id\quad (b=0,d),\qquad Y=duW,\qquad
 T=e^{Y/2}e^{dH_d}e^{Y/2}.
\]
For this section only, $H_0,H_d$ denote centered generators with maximum zero. Centering before comparison removes the two uncoupled energies, which need not be close on the scale of the gain. Suppress $a$ and write $P_N,P_N^{[d]}$ for the finite-spatial-volume gains. Then
\begin{equation}\label{eq:finite}
 NP_N(u)=\lambda_{\max}(H_0+uW),\qquad Nd P_N^{[d]}(u)=\log\norm{T}.
\end{equation}
Indeed the diagonal and off-diagonal entries of $e^{\gamma X}$ are $\cosh\gamma$ and $\sinh\gamma$. The off-diagonal to diagonal ratio gives $e^{-2K_\tau}=\tanh\gamma=a\tanh d$. The scalar per time bond cancels between the two traces. Since $[B,W]=0$, taking the number of time slices to infinity gives exactly the second identity.

At fixed $d$ the resulting pressure converges to the classical pressure as the long spatial directions grow, by the surface bond bound, uniformly in the time length for the spatial cuts. For $m$ time slices, the error in replacing the log trace ratio per spin and unit time by its long-time limit is at most $\log(2)/(md)$, by the matrix dimension. The analog for $P_N$ uses the norm bound in Section~\ref{sec:results}.

\subsection{A local rotation of the single-chain generator}
The rotation is designed to do two things at once. Its phase aligns the one-particle symbols exactly. Its spatial decay ensures that the rotated exchange can still be tested using local spin correlations.

\begin{lemma}[Centered comparison]\label{lem:rotate}
For sufficiently small $d$ there are constants $C_0,C_1$ depending only on $M$, numbers $r_\pm=1\pm C_0d^2$ with $r_->0$, and a row-wise unitary $U=e^G$ such that
\begin{equation}\label{eq:order}
 e^{-C_1dn} U e^{d r_+ H_0} U^* \preceq e^{dH_d}
       \preceq e^{C_1dn} U e^{d r_- H_0} U^* .
\end{equation}
The generator $G$ is a sum of anti-Hermitian row operators. Its order-$m$ terms are row-flip-even Pauli strings on arcs of at most $m+1$ sites, each with coefficient bounded by $C(a\tanh^2d)^m/m$; at most $C(m+1)$ such terms of that order meet a given site.
\end{lemma}

\begin{proof}
Work on a single row and put $\Pi=\prod_j X_j$. Use the Jordan--Wigner variables \cite{LSM,Pfeuty}
\[
 A_j=\Big(\prod_{i<j}X_i\Big)Z_j,\qquad D_j=\Big(\prod_{i<j}X_i\Big)Y_j^{\rm P},
 \qquad Q(C)=i A^{\mathsf T}C D ,
\]
where $Y_j^{\rm P}$ is the Pauli $Y$ matrix. These $2L$ Majoranas anticommute at distinct labels and square to one. In the sector $\Pi=\varepsilon\in\{-1,1\}$ use the shift $R e_j=e_{j+1}$ for $j<L$ and $R e_L=-\varepsilon e_1$. Then $X_0=Q(I)$ and $B=Q(-R)$ on that row in that sector. For instance, $iD_j A_{j+1}=Z_jZ_{j+1}$ for $j<L$, while $iA_1D_L=\Pi Z_1 Z_L$ accounts for the seam. 

For the following calculation use the numerical twist $-\varepsilon$ on an auxiliary full row space, then restrict the even operators to the sector. Individual Majoranas do not preserve the sector.

\emph{Single-particle calculation.}
On coefficient vectors of linear combinations of Majoranas, the commutator with $Q(C)$ acts by twice the block matrix with off-diagonal blocks $iC,-iC^{\mathsf T}$ and zero diagonal. On a mode $R=z$, $|z|=1$, write
\[
 \ell(w)=\begin{pmatrix}0&iw\\-i\overline w&0\end{pmatrix},\qquad
 q=a t^2,\qquad b=\sinh d\cosh\gamma,\qquad x=|a-z|.
\]
The two-by-two multiplication, using $\tanh\gamma=a t$, gives
\begin{align}
 e^{d\ell(-z)} e^{2\gamma\ell(1)} e^{d\ell(-z)}
 &= (1+2b^2x^2)I+
 \frac{2t\,\ell((a-z)(1-qz))}{(1-t^2)(1-a^2t^2)} \notag\\
 &= e^{2d\ell(m_d(z))},\qquad
 m_d(z)=(a-z)\,\omega(z)\, f_d(x),\label{eq:mode}\\
 \omega(z)&=\frac{1-qz}{|1-qz|},\qquad
 f_d(x)=\frac{\arsinh(bx)}{dx},\qquad f_d(0)=b/d.\notag
\end{align}
For example the off-diagonal symbol before factorization is $\sinh(2\gamma)\cosh^2d-\cosh(2\gamma)\sinh(2d)z+\sinh(2\gamma)\sinh^2d\,z^2$. The scalar part is $\cosh(2\arsinh(bx))$ and $|1-qz|^2=(1-t^2)(1-a^2t^2)(1+b^2 x^2)$.

This explains the choice of $\gamma$: the linear factor $a-z$ is exactly that of $K_0$. Since $b=d+O_M(d^3)$ and $0\le x\le1+M$, we have $r_-\le f_d(x)\le r_+$, including the zero mode.

It follows that the row generator is $Q(m_d(R))$ with the numerical twist understood. Indeed $m_d(R)$ is real by complex conjugation symmetry. On the auxiliary full space the two positive matrices realizing the same conjugation on all Majoranas differ by a scalar, since the Majoranas generate the full matrix algebra. Their determinants are one by tracelessness of the quadratics. This fixes the scalar before restriction.

\emph{Removing the phase.}
Let $L_R$ be the real skew matrix on the branch continuous from $q=0$:
\begin{equation}\label{eq:logphase}
 L_R=\log\omega(R)=-\frac12\sum_{m\ge1}\frac{q^m}{m}(R^m-R^{-m}),\qquad
 G_\varepsilon=\frac14\sum_{i,j}(L_R)_{ij}A_i A_j.
\end{equation}
We have $[G_\varepsilon,A_j]=\sum_i(L_R)_{ij}A_i$ and $[G_\varepsilon,D_j]=0$. Thus $e^{-G_\varepsilon}K_d e^{G_\varepsilon}=Q((aI-R) f_d(|aI-R|))$, where $|C|=(C^{\mathsf T}C)^{1/2}$. Combine the restrictions of the two generators by direct sum, and add these generators over rows to obtain $G$.

\emph{Comparing excitation costs.}
A real singular value decomposition of $aI-R$ puts $K_0$ and $U^*K_dU$ in the same commuting basis of signs $i\widetilde A_j\widetilde D_j=\pm1$ with coefficients $x_j$ and $x_j f_d(x_j)$, respectively. More explicitly, write $aI-R=O_A\Sigma O_D^{\mathsf T}$ and $S_j=i\widetilde A_j\widetilde D_j$. Reordering the transformed and original Majoranas in the same way gives $\prod_j S_j=(\det O_A)(\det O_D)\Pi$. On the auxiliary full row space, $\widetilde A_j$ flips just the $j$th sign. Hence every sign list occurs before imposing the physical parity constraint. Relative to all signs positive, the losses satisfy the bounds with factors $r_-,r_+$.

Enforcing the parity constraint changes the all-positive maximum by at most twice the largest coefficient. The all-positive sums for the two twists also differ by $O_M(1)$: their $L$-point momentum grids differ by $\pi/L$, and $|a-e^{ik}|$ and $d^{-1}\arsinh(b|a-e^{ik}|)$ are uniformly Lipschitz in $k$. Write $h_0,h_d$ for a pair of centered eigenvalues of this row. Replacing the two all-positive reference energies by the two actual row maxima gives
\[
 r_+ h_0-C_M\le h_d\le r_- h_0+C_M .
\] Exponentiating in the common basis and multiplying over rows proves \eqref{eq:order}; no operator monotonicity of the exponential is required.

\emph{Locality across the seam.}
For $m<L$, each term from $R^m$ away from the seam contains $A_{j+m}A_j$ on the directed arc of $m$ steps. Across the seam its numerical factor $-\varepsilon$ becomes $-\Pi$ after the two sectors are assembled. Multiplication by $\Pi$ cancels the intervening $X$ string on the complementary arc. For $m\ge L$ label the whole row as the support; a power of $-\varepsilon$ contributes at most a row flip. The inverse shift is treated identically. For example, writing $j+m=r+vL$ with $1\le r\le L$, the assembled positive-shift term is $(-\Pi)^v A_r A_j$. Terms with $r=j$ cancel against the inverse-shift terms. The two directions give at most $C\min(L,m+1)$ strings through a site, proving the claim.
\end{proof}

\subsection{A local estimate relative to the interchain correlation}
Let $\xi$ be a top unit eigenvector of $H_0+vW$ at any $v\ge0$ and $\psi$ one of $T$ at $u\ge0$. Only these two types of vectors will be used. Write $\langle\cdot\rangle$ for expectation in either type.

\begin{lemma}[Endpoint estimates]\label{lem:endpoints}
For $d$ sufficiently small and some $C_2=C_2(M)$ independent of the volume,
\begin{equation}\label{eq:endpoints}
 \av{U^{\pm1}W U^{\mp1}}\ge \alpha\av{W},\qquad \alpha=1-C_2d^2>0 .
\end{equation}
\end{lemma}
\begin{proof}
In the $Z$ basis the transfer matrix is strictly positive, while the quantum generator becomes nonnegative and irreducible after a scalar shift ($a>0$). Thus both top eigenspaces are simple. In the $X$ basis the $Z_i$ are bit flips. Both matrices have nonnegative entries there, allowing a scalar shift for the generator: in $T$ the diagonal exponentials in $Z$ are exponentials of nonnegative flip matrices in this basis, while $e^{\gamma X_0}$ is positive diagonal. The $X$-basis matrices need not be irreducible, but simplicity ensures that these same eigenvectors can be chosen nonnegative in this basis, and for Pauli products on subsets $A,D$,
\begin{equation}\label{eq:xpos}
 |\av{X_A Z_D}|\le\av{Z_D}.
\end{equation}
\emph{A uniform intrachain reference.}
Equal-time $Z$ products obey both Griffiths inequalities \cite{KS68}: for $T$, the ratio $\Tr(Z_D T^m)/\Tr(T^m)$ is the expectation of the product of the marked spins on a single slice of the classical time cylinder. The diagonal half-weights join across the trace, so the spatial bonds have strengths $d,du$. Sending $m\to\infty$ gives $\av{Z_D}_\psi$. For the quantum generator take the ordinary Lie--Trotter limit at fixed finite volume and inverse temperature, then send the inverse temperature to infinity.

Every intrachain bond has mean at least $c_0>0$ uniformly in the volume and small $d$. Delete all other spatial interactions on \emph{every} slice of the finite classical time cylinder before taking limits. This is Griffiths monotonicity on the full space--time graph, not a formula for a quantum derivative in terms of equal-time covariance. The remaining two-spin generator $a(X_1+X_2)+w Z_1 Z_2$ has maximum $\sqrt{4a^2+w^2}$ for $w>0$, giving mean $(4a^2+1)^{-1/2}$ at $w=1$. Up to a positive scalar, the isolated transfer matrix on the even spin-flip subspace, in the symmetric aligned and antialigned basis, is
\[
 \begin{pmatrix} e^d\cosh(2\gamma)&\sinh(2\gamma)\\
 \sinh(2\gamma)&e^{-d}\cosh(2\gamma)\end{pmatrix} .
\]
Its top vector has bond mean $[1+\tanh^2(2\gamma)/\sinh^2 d]^{-1/2}$. Since $\tanh(2\gamma)=2at/(1+a^2t^2)$, both means are at least $c_0=(1+4M^2)^{-1/2}$.

\begin{figure}[tbp]
\centering\includegraphics[width=.955\linewidth]{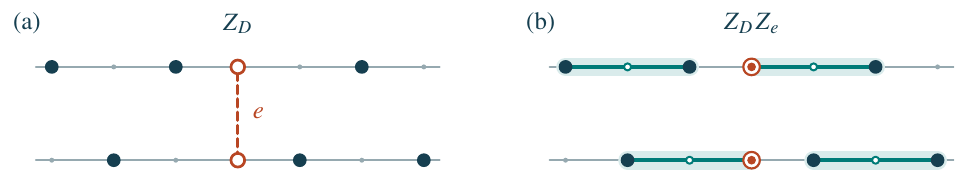}
\caption{Keeping the interchain correlation in the bound. (a) The dark sites carry the $Z$ factors of a string that is odd in each row. The rings mark the endpoints of the interchain bond $e$. (b) Multiplying by $Z_e$ leaves even parity in each row. Pairing consecutive marks gives four paths in this example. The intermediate spins cancel because $Z_i^2=1$.}\label{fig:arcs}
\end{figure}

\emph{Paying for a string with intrachain bonds.}
Let $Z_e$ be an interchain bond. Let a Pauli string $O$ be supported on two row arcs containing its respective endpoints, with $S$ their union. The arcs are containing labels, not necessarily the actual support; if an arc fills its row, cut the ring at any bond for the pairing below. Suppose $O$ is odd under the flip of \emph{each} row. Write $O$ as a phase times $X_A Z_D$. On each arc $Z_D Z_e$ contains an even number of $Z$'s and can be represented by a product of nearest-neighbour bonds by pairing consecutive marks. At most $|S|$ bonds suffice (Figure~\ref{fig:arcs}). Griffiths twice and \eqref{eq:xpos} give
\begin{equation}\label{eq:string}
 |\av O|\le\av{Z_D}\le c_0^{-|S|}\av{Z_e},
 \quad\text{since}\quad \av{Z_e}\ge\av{Z_D}\av{Z_DZ_e}\ge c_0^{|S|}\av{Z_D}.
\end{equation}
It matters that the right side contains the small expectation $\av{Z_e}$, not a constant.

\emph{Summing the strings.}
The factor $c_0^{-|S|}$ grows exponentially with the length of the support. We absorb it into an exponentially weighted sum. For an expansion $A=\sum_\nu c_\nu M_\nu$ into Pauli strings with support labels $S_\nu$ (allowed to be larger than the actual support), write
\[
 |A|_\mu=\sup_i\sum_{\nu:\ i\in S_\nu}|c_\nu|e^{\mu|S_\nu|}.
\]
Ignore separately recorded scalars in commutators. A nonzero commutator needs intersecting labels and is assigned their union. For $\mu>\eta\ge0$ this gives
\begin{equation}\label{eq:comm}
 |[A,B]|_\eta\le\frac{4}{e(\mu-\eta)}|A|_\mu |B|_\mu,\qquad
 |\ad_{A_1}\cdots\ad_{A_m} B|_\eta
 \le m!\left(\frac{4}{\mu-\eta}\right)^m |B|_\mu\prod_i |A_i|_\mu.
\end{equation}
Indeed split according to the label containing the specified site, sum over an intersection site, and bound $s e^{-(\mu-\eta)s}$ by $1/[e(\mu-\eta)]$. Subdivide the exponent loss into $m$ equal parts and use $(m/e)^m\le m!$.

Fix $\mu>\eta>\log(1/c_0)$. Lemma~\ref{lem:rotate} gives $|G|_\mu\le C\sum_{m\ge1}(m+1)e^{\mu(m+1)}q^m/m=O_M(d^2)$. Choose $d_0$ so that $q e^\mu\le1/2$ and $4|G|_\mu/(\mu-\eta)\le1/2$. Consequently $UK_0U^*$ and $UWU^*$ have bounded $|\cdot|_\eta$ by the commutator series. For $e^{\pm\ad_G} Z_e-Z_e$ the total $\eta$-weighted coefficient sum is $O_M(d^2)$, since all the union labels still contain the original endpoints. Successive commutators attach overlapping row arcs without changing either odd parity. Applying \eqref{eq:string} termwise and summing over $e$ proves \eqref{eq:endpoints}.
\end{proof}

\subsection{The lower and upper comparisons}
The two bounds are asymmetric. In the lower bound a trial vector suffices; in the upper bound we must keep control of the eigenvector to which Lemma~\ref{lem:endpoints} applies.

\paragraph{Lower bound.}
For Hermitian $Y,A$ one has $\log\norm{e^{Y/2}e^A e^{Y/2}}\ge\lambda_{\max}(A+Y)$. Indeed if the norm is $b$ then $e^A\preceq b e^{-Y}$, and the logarithm is operator monotone. Apply this after the lower comparison in \eqref{eq:order}. Test the sum on $U\xi$, with $\xi$ a top vector of $r_+H_0+\alpha u W$. By \eqref{eq:endpoints},
\begin{equation}\label{eq:lb}
 P_N^{[d]}(u)\ge r_+P_N(\alpha u/r_+)-C/L .
\end{equation}

\paragraph{Upper bound.}
The transfer matrix fixes the top vector, so we cannot rotate the trial vector as before. Instead we add an outer factor to rotate the source. In the top state $\psi$ of $T$ the correction
\[
 V=du(\alpha^{-1}UWU^*-W),\qquad A=d r_- U H_0 U^*
\]
has $\av V_\psi\ge0$. As $T\succeq\norm T\,|\psi\rangle\langle\psi|$ and $\av{e^V}_\psi\ge e^{\av V_\psi}$,
\begin{equation}\label{eq:outside}
 \norm T\le\norm{e^{V/2}T e^{V/2}}\le e^{Cdn}\norm{e^{V/2}e^{Y/2}e^A e^{Y/2}e^{V/2}}.
\end{equation}
The last bound is \eqref{eq:order} under congruence. The correction has turned $Y+V$ into an exactly rotated source. We now show that combining the exponentials costs only $O(Nd^3u^2)$ in the logarithm.

Set $R(s)=e^{sA}e^{sY}e^{sV}$, $0\le s\le 1/2$. The last norm in \eqref{eq:outside} is $\norm{R(1/2)}^2$. The order of multiplication matters: the following logarithmic derivative places only the \emph{small} generators outside the commutators with $A$:
\[
 L(s):=R(s)^{-1}R'(s)=V+e^{-s\ad_V}Y+e^{-s\ad_V}e^{-s\ad_Y}A .
\]
The generator $A$ occurs only inside the two conjugations. In particular no term of the form $[A,[A,Y]]$ appears. Such a term would have just one power of $u$.

In the Hermitian part $\operatorname{Re}C=(C+C^*)/2$ all terms with an odd total number of commutators vanish. Every remaining nonconstant term contains at least two commutations with the small sources. We have $|V|_\eta+|Y|_\eta\le Cdu$ and $|A|_\eta\le Cd$ apart from its scalar. Apply \eqref{eq:comm} from $\eta$ to zero, sum the binomial coefficients at each order and use $\norm{B}\le N|B|_0$ for nonempty labels. This gives, for $0\le u\le1$,
\[
 \norm{\operatorname{Re}L(s)-(V+Y+A)}
 \le CN(d+du)\sum_{m\ge2}(Cdu)^m\le CNd^3u^2 .
\]
The scalar part of $A$ cancels exactly here. With $b=\lambda_{\max}(V+Y+A)+CNd^3u^2$ we have $(RR^*)'=2R(\operatorname{Re}L)R^*\preceq 2b RR^*$. Integrating gives $\log\norm{R(1/2)}^2\le b$. Since $V+Y+A=d U(r_-H_0+u W/\alpha)U^*$, \eqref{eq:outside} yields
\begin{equation}\label{eq:ub}
 P_N^{[d]}(u)\le r_- P_N(u/(\alpha r_-))+Cd^2u^2+C/L .
\end{equation}

\paragraph{Absorbing the remainder.}
At finite volume the top eigenvalue is simple, so $P_N'(v)=\av W_v/N$, where the subscript denotes the state of $H_0+vW$. In each bond mean delete all other spatial bonds on every time slice before taking the quantum limit. Integrating the resulting two-spin lower bound gives, for $0\le u\le1$,
\[
 P_N(u)\ge\frac{|E_\perp|}{N}\big(\sqrt{4a^2+u^2}-2a\big)
 \ge \frac{u^2}{2(\sqrt{4M^2+1}+2M)}=:c_M u^2 ,
\]
where $E_\perp$ is the set of interchain bonds.

Take the spatial limits in \eqref{eq:lb} and \eqref{eq:ub} at fixed $a,d,u$; the $C/L$ terms disappear. Since $P_{a,h}(0)=0$, convexity gives $P_{a,h}((1+v)x)\ge(1+v)P_{a,h}(x)$ for $v\ge0$. Indeed, put $x=u/(\alpha r_-)\ge u$. Monotonicity gives $P_{a,h}(x)\ge P_{a,h}(u)\ge c_Mu^2$ even if $x>1$, since the quadratic lower bound is used only at $u$. Thus the extra $Cd^2u^2$ is absorbed by a further factor $1+O_M(d^2)$ in the upper argument. Dropping the favorable prefactors $r_+\ge1$ and $r_-\le1$ proves \eqref{eq:comparison}.

\subsection{A finite-ring refinement at criticality}\label{sec:ring}
At $a=1$, the coupling comparison \eqref{eq:comparison} also holds with the finite-space gains $P_N,P_N^{[d]}$ of \eqref{eq:finite}, for every $L\ge3$ and the transverse boundaries specified there. Time is still infinite. Here is why the $C/L$ terms can be removed in this case, after enlarging $C_0$ if necessary.

The mode comparison in Lemma~\ref{lem:rotate} leaves one issue: different twists sample the dispersion at different momenta. For a finite ring we need relative control even of the difference between the two sums of mode energies. Concavity gives it without separately estimating the two sums.

In the positive row-flip sector $\det(I-R)=2$, so the two orthogonal changes of Majorana basis have determinant product $+1$ and the all-positive configuration of signs has the required parity. For the negative twist, before sector restriction, a zero mode allows either parity at the same energy. Thus imposing the required parity costs nothing. Thus the two uncentered sector maxima come from the midpoint and left-endpoint sums on the uniform $L$-interval partition of $[0,2\pi]$, respectively, of the functions
\[
 F_0(k)=2\sin(k/2),\qquad F_d(k)=d^{-1}\arsinh(s_d\sin(k/2)),\qquad s_d=\sinh(2d).
\]
Let $\Delta_i$ be the midpoint sum minus the left sum for $F_i$. The endpoints agree, so the left sum is the trapezoidal sum. Both functions are concave and
\[
 F_d''(k)= F_0''(k)\,\frac{s_d(1+s_d^2)}{2d(1+s_d^2\sin^2(k/2))^{3/2}} .
\]
The multiplier lies in $[r_-,r_+]$ for a sufficiently large fixed $C_0$. Concavity of $F_d-r_-F_0$ and $r_+F_0-F_d$ then gives $0\le r_-\Delta_0\le\Delta_d\le r_+\Delta_0$. The loss from the physical maximum is the sum of the mode losses and, only in the negative sector, this sector difference. Both obey the same comparison, so \eqref{eq:order} holds with $C_1=0$. The subsequent proof applies in finite volume: the isolated-bond lower bound uses at least $N/2$ interchain bonds and hence absorbs the $d^2u^2$ term before any spatial limit. This refinement compares two finite-system gains; it does not give a fractional power at fixed $L$.

\backmatter
\section*{Declarations}

\bmhead{Related work}
The classical precursor and its supporting files are archived in \cite{QiuPressure}; the related magnetic-response manuscript is archived in \cite{QiuResponse}. The working draft \emph{Interchain entanglement and the energy of weakly coupled critical Ising chains} also derives the zero-field amplitude by a continuous-time argument. The present proof uses the relative transfer-matrix comparison and does not rely on that draft.

\bmhead{Data availability}
The results in this article are analytic. The figures show schematics and evaluations of the displayed expressions, not empirical data.

\bmhead{Use of generative AI}
Generative AI tools (OpenAI Codex) were used extensively to develop candidate arguments, examine proof steps, search the literature, draft and revise the text, and prepare the diagrams and typesetting. Internal AI-assisted checks do not constitute independent mathematical verification.

\begin{appendices}
\renewcommand*{\theHequation}{app.\Alph{section}.\arabic{equation}}
\renewcommand*{\theHfigure}{app.\Alph{section}.\arabic{figure}}

\section{The fixed-plane input via a moment comparison}\label{sec:classical}
We give the classical argument needed above so that the amplitude transfer does not require a uniform theorem on degenerating lattices.

The fixed-height and bulk critical laws and the width comparison appear in \cite[Theorem~1 and Section~3, Eq.~(5)]{QiuPressure}; see also \cite{ShmaloPressure} for the bulk square law. We apply the local argument of \cite[Theorem~2]{QiuPressure} also to open stacks, counting only existing interfaces. Finite stacks have open transverse ends as both planar sizes grow; in the bulk all three sizes grow. Flipping alternate planes on open stacks or even transverse periods gives $F_{h,K}(-s)=F_{h,K}(s)$.

\begin{proposition}[Classical input]\label{prop:planes}
Let $0<K_x,K_\tau<\infty$ be fixed. If $\eta=\sinh(2K_x)\sinh(2K_\tau)=1$, then for each $h\in\HH$, as $s\to0$,
\begin{equation}\label{eq:class}
 F_{h,K}(s)\sim A_{h,K}|s|^{8/7},\qquad
 \left(\frac{A_{h,K}}{A_{h,\square}}\right)^7
 =\frac{\sinh(2K_x)+\sinh(2K_\tau)}2,\qquad 0<A_{h,K}<\infty .
\end{equation}
For every such $K$, critical or not, the right derivative at zero is $\rho_h(1-\eta^{-2})_+^{1/4}$, and the left derivative is its negative. For $s\ge0$ and $h<\infty$,
\begin{equation}\label{eq:stack}
 \kappa_h F_{h,K}(s)\le F_{\infty,K}(s)\le F_{h,K}(\kappa_h s).
\end{equation}
\end{proposition}

\paragraph{Why a boundary estimate is needed.}
A bare surface bound on the pressure need not be small compared with the weak-coupling increment. Instead we compare the \emph{increments} under free and plus boundary conditions. The first step replaces the plus boundary by shifts in spin moments. For a fixed window, planar scaling gives a wired moment limit common to all fixed critical geometries. A boundary error smaller than the area then permits tiling. We take the width limit last.

\subsection{A finite-graph estimate}
We first bound the effect of a positive boundary using a deterministic shift of each spin in a zero-field moment. At order two this is the familiar upper bound on the truncated two-point function \cite{GHS,DSS}. We include the all-order switching argument; for the current formalism and switching on common edges see \cite{ADS15,Aiz25}.

\begin{lemma}[Magnetization shift]\label{lem:shift}
On a finite Ising graph with nonnegative pair couplings and fields $b_i\ge0$, let $m_i=\av{\sigma_i}_b$. For any list of vertices, allowing repetitions,
\begin{equation}\label{eq:shift}
 \av{\prod_{r=1}^l\sigma_{i_r}}_b
 \le \av{\prod_{r=1}^l(\sigma_{i_r}+m_{i_r})}_0 .
\end{equation}
The zero-field expectation uses the same ordinary graph and couplings.
\end{lemma}
\begin{proof}
First take a set $S$ of distinct marks. Join each vertex $i$ to a fixed plus ghost by an edge of weight $b_i$. A current $n$ gives nonnegative integer multiplicities to the edges, with weight $w_b(n)=\prod_e J_e^{n_e}/n_e!$, where $J_e$ includes the field couplings. Write $Z_b(S)$ for the sum with odd degrees at exactly $S$ among ordinary vertices. Spin expansion gives $\av{\sigma_S}_b=Z_b(S)/Z_b(\varnothing)$. In all connectivity tests below discard the ghost and its incident edges, but retain their weights and their contributions to degrees.

\begin{figure}[!hbtp]
\centering\includegraphics[width=.94\linewidth]{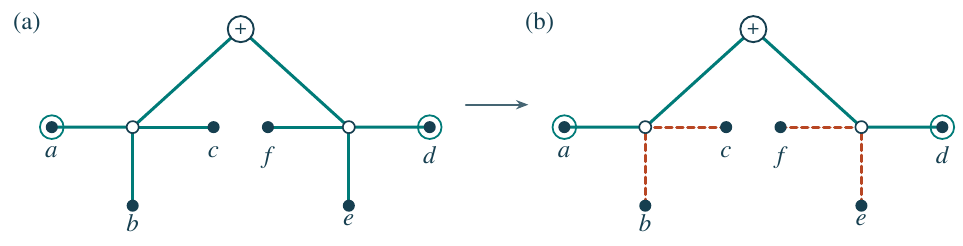}
\caption{Switching on ordinary edges. (a) Each edge has one copy in the first current and the second current is empty. Removing the ghost $+$ leaves two components, each with three marks. Choose $a,d$ as representatives (rings). (b) Switch the paths $b$ to $c$ and $e$ to $f$ to the second current (dashed). The first current now has sources $a,d$, separated in the ordinary graph even though both connect to the ghost.}\label{fig:switching}
\end{figure}

\emph{Switching.}
In $Z_b(S)Z_0(\varnothing)$ let $N=n+\ell$ be the sum of the two currents; only $n$ has field edges. In each ordinary component of $N$ containing an odd number of marks, choose its first mark in a fixed order. Call the representative set $I$. In every component there are now an even number of marks from $S\setminus I$. Pair them deterministically along a fixed spanning tree and take the symmetric difference of the paths. Switching the color of the first labeled copy of each selected edge changes the sources to $I$ and $S\setminus I$. For fixed $N$ use labeled edge copies: each admissible coloring has weight $w_b(N)$, the switched copies depend only on $N,S$, and the operation is an involution preserving the representative event. No field edge is switched (Figure~\ref{fig:switching}).

In the first switched current the vertices of $I$ are necessarily in distinct ordinary components. Dropping all other restrictions on the two currents gives
\[
 Z_b(S)Z_0(\varnothing)\le\sum_{I\subseteq S} D_b(I)Z_0(S\setminus I),
\]
where $D_b(I)$ is the $I$-source weight with the stated separation.

\emph{Separating the representatives.}
We claim $D_b(I)\le Z_b(\varnothing)\prod_{i\in I}m_i$. Induct on $|I|$, starting with the empty set. Fix $i\in I$ and expose its ordinary component $C$, disjoint from $I\setminus\{i\}$. All crossing ordinary edges have multiplicity zero. The inside weight is that of a connected ordinary component with the single source $i$; the outside weight is the separated weight on the induced complement. Field edges on both sides are retained; the fixed ghost imposes no extra constraint. Apply the induction hypothesis outside and increase each exterior magnetization to its full-graph value by Griffiths. What remains, summed over $C$, is at most $Z_b(\{i\})$: the complement is now sourceless and the restriction excluding other marks from $C$ may be dropped. This proves the claim. Dividing by the two empty-source sums now gives
\[
 \av{\sigma_S}_b\le\sum_{I\subseteq S}\av{\sigma_{S\setminus I}}_0\prod_{i\in I} m_i,
\]
which is \eqref{eq:shift} for distinct marks.

For repetitions reserve one occurrence of each vertex of odd multiplicity. On the right retain only terms choosing shifts among the reserved occurrences; all other factors pair to one. Discarded terms are nonnegative by Griffiths. This proves the list version.
\end{proof}

\subsection{The bounded window}
Fix a critical pair $K$ and a finite $h$. Put $w=\sinh(2K_x)$ and
\[
 d_x=\frac{2}{\sqrt{1+w^2}},\quad d_\tau=\frac{2w}{\sqrt{1+w^2}},\quad
 D_K=d_xd_\tau=\frac{4w}{1+w^2},\qquad s=D_K\delta^{7/4}.
\]
The isoradial embedding with spacings $d_i\delta$ has rhombus side $\delta$. Indeed $d_i=2\cos\theta_i$ with $\theta_i=2\arctan(\tanh K_i)$ and the complementary half-angle yields $\tan((\pi/2-\theta_i)/2)=e^{-2K_i}$ in the white-spin convention of \cite{CIM23}. The angle bound is needed only at fixed $K$.

\paragraph{The reference window.}
For integer $k$ let $M_i=\lfloor(d_i\delta)^{-1}\rfloor$ and take the sites strictly inside the rectangle with side lengths $kM_i$ in lattice spacings. Use reference coordinates $(x/M_x,y/M_\tau)$ on $\Omega_k=(0,k)^2$. Physical coordinates differ by factors $d_i\delta M_i\to1$. Write $M_b(E)=\E_b[e^{S_E}]$ for the exponential moment of
\[
 S_E=s\sum_{z\in E}\sum_{j=1}^{h-1}\sigma_{z,j}\sigma_{z,j+1}
\]
in $h$ independent planes in this box, with support $E$ and boundary $b$: free ($f$), exterior plus ($+$), or one independent fair exterior sign per plane ($w$). For the wired law ($w$) of \cite{CIM23}, identify all exterior neighbors in each plane with a single spin, retaining every boundary bond. Its even interior moments equal the plus moments by spin flip. Omit $E$ for the whole window. Then $2^{1-h}M_+\le M_w\le M_+$: retain the two all-equal sign choices for the first bound, and for the second expand the sources, observing that averaging the signs deletes terms with odd degree in any layer and that plus moments are nonnegative.

By the critical case of \cite[Theorem 1.3]{CIM23}, for distinct interior points the wired even spin moments multiplied by $\delta^{-l/8}$ for $l$ spins converge to universal continuum moments with the same normalization $C_\sigma^l$ for all fixed $K$. In particular the plus mean at distance $r$ from the boundary satisfies
\begin{equation}\label{eq:one}
 m_+(z)\le C_K (\delta/r)^{1/8} .
\end{equation}
Here $r$ is the \emph{uncapped} distance in reference coordinates and the constant is independent of $k$. The ratio of the physical and reference distances tends to one uniformly in $k$. For $r/\delta$ large, construct an interior plus rectangle in physical coordinates, placing $z$ near the horizontal quarter point and the vertical midpoint. Round the sides to the lattice with error $O_K(\delta)$, preserving half-turn symmetry. The half-turn image of $z$ is a second, separated interior point. After translation and division by $r$ the rectangle approximates a square of side $1/2$ with error $O_K(\delta/r)$. Shrinking the domain increases the mean. Symmetry and positive association bound its square by the two-point function in this box, which is $O_K((\delta/r)^{1/4})$ by rescaling. If uniformity failed, a sequence with $\delta\downarrow0$, arbitrary $k$ and $r/\delta\to\infty$ would contradict the separated-point limit in this rescaled geometry. Bounded $r/\delta$ is immediate.

\paragraph{Uniform integrability of the expansion.}
We bound the exponential moment term by term. The estimates also cover extra fields of strength at most $C\delta^{15/8}$ used below. Spread each lattice sum over cells of area $1/(M_xM_\tau)$, setting the integrand to zero in unfilled cells. Each overlap supplies the prefactor $sM_x M_\tau=(1+o(1))\delta^{-1/4}$, one factor $\delta^{-1/8}$ per spin; fields supply at most a constant times one such factor.

For a list of $l$ insertions use one continuous location per overlap or field, \emph{before} rounding to the lattice. Let $r_i$ be the minimum of $1$, the distance to the boundary and all distances to other marks. In each plane place disjoint nonadjacent boxes of radii at most $r_i/8$ and comparable to $r_i$ about the rounded marks with $r_i>C_K\delta$. To make the choice precise, let $L_K\delta$ bound both the rounding displacement and one lattice step in reference coordinates. Choose $C_K$ so large that $L_K\delta<r_i/64$ at each boxed insertion. This margin covers the displacement of both centers and a full lattice step, even if the second mark has no box. The interior-rectangle argument for \eqref{eq:one} applies to each such box. By using distances to \emph{all} marks, every unboxed mark is outside these boxes. In the untilted product law, given the exterior (including the exterior signs when wired), the interiors are independent and the absolute conditional means are bounded by the corresponding plus means by boundary monotonicity and spin flip \cite{FKG}. For small $r_i$ use $|\sigma|\le1$ and $\delta^{-1/8}\le C_K r_i^{-1/8}$. The absolute value of the normalized \emph{spin expectation}, not the expectation of its absolute value, is therefore at most
\[
 C_{h,k,K}^{\,l}\prod_i r_i^{-1/4},
\]
including coincident lattice labels. The integral of the product is at most $C_k^l(l!)^{1/4}$, as in \cite[Lemma 8.3]{CSZ17}. Indeed split the distances into earlier and later marks, keeping the boundary and the cap in both. Writing the two distances as $r_i^-,r_i^+$ gives $r_i\ge r_i^- r_i^+$. Cauchy--Schwarz and reversal reduce the claim to sequential integration with exponent $1/2$ using earlier marks only. The area within distance $b<1$ of the boundary or the earlier marks is at most $C_k(b+i b^2)$. Splitting the distance integral at $i^{-1/2}$ costs at most $C_k i^{1/4}$ per insertion.

For $l$ overlaps the layer degrees sum to $2l$, and sign averaging kills every term with an odd layer degree. At distinct points the remaining layer moments supply the factor $\delta^{l/4}$, canceling the mesh prefactor. Dominated convergence for each moment and the summable exponential tail give a limit $W_{h,k}=\lim_{\delta\downarrow0} M_w\ge1$ independent of $K$. The same bound shows that on a unit box, with plus boundaries and bounded multiples of the stated overlap and field strengths, the log moment is bounded by $C_{h,K}$. No uniformity in $h$ or in the rhombus angle is needed for this step.

\subsection{An error smaller than area}\label{sec:small}
For $k\ge4$ we show
\begin{equation}\label{eq:collar}
 0\le \log M_+-\log M_f\le C_{h,K} k^{15/8} .
\end{equation}
We will repeatedly bound a log increment from above by pinning the unit grid to plus in all layers. Indeed interpolate the added nonnegative fields or bonds from zero, keeping every background coupling. The derivative is a sum of nonnegative multiples of spin-product expectations, increased by positive pinning fields by Griffiths \cite{KS68}. Pinning therefore bounds the \emph{increment}, without charging the bare cost of the grid. The same argument, adding the exterior plus field, gives the lower inequality in \eqref{eq:collar}.

Use reference coordinates for all grid lines and distances. Let $Q$ consist of sites at distance strictly greater than one from $\partial\Omega_k$. In the plus log moment, restoring the collar to $S_Q$ costs $O_{h,K}(k)$: pin the unit grid including the inner rim, cancel the core and use the unit-box bound on $O(k)$ cells. Each unit length of grid costs $O_{h,K}(\delta^{3/4})$ in overlap sources. For a lower bound on the free log moment discard the collar sources.

\paragraph{The cost of the induced fields.}
Restrict only the sources to $Q$. Apply Lemma~\ref{lem:shift} on the full uncoupled window, with the plus boundary as a nonnegative field on the adjacent sites. The exponential series has nonnegative coefficients in spin monomials, so
\[
 \begin{gathered}
 M_+(Q)\le \exp\!\left(s(h-1)\sum_{z\in Q} m_+(z)^2\right)
 \E_f\exp\!\left(S_Q+\sum_{z\in Q,j} b_{z,j}\sigma_{z,j}\right),\\
 0\le b_{z,j}\le 2s m_+(z).
 \end{gathered}
\]
Here $b_{z,j}$ is $s m_+(z)$ times the degree of row $j$ in the ladder. In a core cell $C$ at distance $l=\operatorname{dist}(C,\partial\Omega_k)\ge1$, \eqref{eq:one} bounds the constant term in the log by $C_{h,K} l^{-1/4}$ and the fields by $C_K\delta^{15/8}l^{-1/8}$. Pin the unit grid, retaining $S_Q$ in both numerator and denominator of the field increment. Write $U$ for the overlap source in the open cell and $V$ for the field term with uniform strength $C_K\delta^{15/8}$. Put $t=l^{-1/8}$. Each field is at most $tC_K\delta^{15/8}$, so Griffiths bounds the increment by that for $tV$. By convexity and the unit-box estimate,
\[
 g(t):=\log\E_+ e^{U+tV}-\log\E_+ e^U
 \le t g(1)\le t\log\E_+ e^{U+V}\le C_{h,K}\, t .
\]
We used $\E_+ e^U\ge1$ only after extracting the factor $t$. Grid sites can be assigned to an adjacent core cell, with an additional bound $C_{h,K}\delta^{7/8}l^{-1/8}$ for the field per unit length. There are $O(k)$ cells at each integer distance, so summing both costs gives \eqref{eq:collar}.

\paragraph{Tiling and the limiting amplitude.}
Tile a large torus by these windows with one separating line in each direction, taking planar periods divisible by $kM_x,kM_\tau$, respectively. For the lower bound cut the planar bonds joining windows to separators and omit the separator sources; for the upper bound pin the separating lines. Both comparisons follow by interpolating the sources as above. One period has $k^2 M_x M_\tau$ sites per layer, with $D_K\delta^2 M_xM_\tau\to1$. Its separating lines cost $O_{h,K}(k\delta^{3/4})$ in the log ratio and hence disappear at fixed $k$. With $w_{h,k}=\log W_{h,k}/(h k^2)$ we obtain
\begin{equation}\label{eq:box}
 w_{h,k}-C_{h,K}k^{-1/8}\le \liminf_{\delta\downarrow0}\frac{F_{h,K}(s)}{D_K\delta^2}
 \le \limsup_{\delta\downarrow0}\frac{F_{h,K}(s)}{D_K\delta^2}
 \le w_{h,k}+\frac{\log2}{k^2} .
\end{equation}
Letting $k\to\infty$ proves existence and equality of these limits for any two fixed geometries, without presupposing convergence of the centers $w_{h,k}$.

The limit is positive. Tile instead by free unit boxes retaining only one interface. In the unit box the free two-point function on two sufficiently close, disjoint interior patches is at least $c_K\delta^{1/4}$. Indeed by \eqref{eq:shift} it is bounded below by the plus two-point function minus the product of means. On a fixed interior compact set the product is $O_K(\delta^{1/4})$, whereas the normalized plus two-point limit diverges as the two continuum points merge \cite{CHI15,CIM23}. Choose two positive-area patches with separated closures on which the limiting lower bound has a positive margin; convergence is uniform on this compact set of separated pairs. The second moment of that interface source is therefore bounded away from zero by summing the squared two-point function on the patch pair, since $s^2\delta^{-4}\delta^{1/2}=D_K^2$. The free exponential moment exceeds one by a fixed amount by symmetry and the quadratic term. Since $s^p=D_K^p\delta^2$ and $D_\square=2$, the common positive limit in \eqref{eq:box} gives $(A_{h,K}/A_{h,\square})^7=2/D_K$, as claimed.

\subsection{Width and the two slopes}
For \eqref{eq:stack} work with a large transverse period $n$ divisible by $h$ and $h-1$. For the upper bound delete one residue class of interfaces modulo $h$ and multiply the remaining couplings by $\kappa_h$. The geometric mean of the $h$ resulting exponential weights is the original weight. H\"older's inequality and factorization over the open blocks give the result.

For the lower bound partition the interfaces into successive segments of $h-1$ bonds in the row direction. Add them one segment at a time. By Griffiths the increment of each segment is at least its increment in the absence of the preceding segments, even though consecutive segments share a row. Each isolated segment contributes an $h$-plane log increment, and there are $n/(h-1)$ segments. This gives the factor $\kappa_h$. Taking spatial limits proves \eqref{eq:stack}. The bulk lower and upper normalized limits are therefore between $\kappa_h A_{h,K}$ and $\kappa_h^p A_{h,K}$ for every $h$. Taking $h=2$ first gives positive finite bounds. The ratio of the limsup to the liminf is at most $\kappa_h^{p-1}\to1$. The finite amplitudes converge to the bulk amplitude, transferring the anisotropy formula.

\paragraph{Slopes at zero coupling.}
Finally let $m_R$ be the central plus mean on a planar square of radius $R$, and $m=\lim m_R$. Keep the transverse ends open for finite $h$ and use even transverse periods at least four for the bulk. For the lower bound impose plus conditions only in the planar directions and take the tangent at zero. For the upper bound take planar tori of side lengths at least $2R+3$. These boundary choices give the same thermodynamic increment by the surface bond bound.

For $s\ge0$ condition on the exterior of two planar squares centered at the endpoints of a single interplane bond. At zero coupling on all interfaces touching the squares the conditional laws factorize and the absolute central means are bounded by $m_R$. With the exterior spins fixed, increasing only these couplings to $v$ changes the conditional bond mean by at most $3|B_R|v$ since each covariance is bounded by one and there are at most $3|B_R|$ such bonds. Average over the actual exterior, integrate in $v$ and take the thermodynamic limit to obtain
\[
 \rho_h m^2 s\le F_{h,K}(s)\le\rho_h\big(m_R^2 s+\tfrac32 |B_R|s^2\big).
\]
Here $B_R$ is the planar square, and the lower tangent uses that every finite plus mean dominates $m$. Take $s\downarrow0$ before $R\to\infty$. At $\eta=1$, \eqref{eq:class} and the lower tangent force $m=0$; below this value compare upwards to criticality. For $\eta>1$ use the rectangular magnetization formula of Chang \cite{Chang52}; see \cite[Theorem~3.6]{CHM24} for the long-distance two-point limit. In \cite{CHM24} the spins live on faces and the angles label the separating edges. Thus our horizontal and vertical spin bonds use their vertical and horizontal angles, respectively. Writing $\tan\vartheta_i=1/\sinh(2K_i)$ in spin-bond coordinates gives $\tan\vartheta_x\tan\vartheta_\tau=\eta^{-1}$. In the infinite plus state,
\[
 m^2\le\av{\sigma_0\sigma_{ne_x}}_+\le m_R^2\qquad (n>2R+2)
\]
by positive association and conditioning outside the disjoint squares. Letting $n$ and then $R$ grow identifies the two-point limit with $m^2=(1-\eta^{-2})^{1/4}$. Alternating layer signs gives the left slope. For square planes this recovers the coefficient of \cite[Eq.~(2.14)]{LS73} as a thermodynamic right derivative without the interchange of limits discussed there after Eq.~(2.9b).

\end{appendices}

\setlength{\bibsep}{.78em plus .1em minus .05em}
\bibliography{references}
\end{document}